\documentclass[a4paper,11pt]{article}
\usepackage{jheppub}
\usepackage{slashed}
\usepackage{physics}

\usepackage{cleveref}

\crefname{equation}{Eq.}{Eqs.}
\crefname{figure}{Fig.}{Figs.}
\crefname{section}{Sec.}{Secs.}

\usepackage{booktabs}

\newcommand{\mrec}{{m_{\mathrm{rec}}}}

\newcommand{\phid}{{\phi_D}}

\newcommand{\calL}{{\mathcal{L}}}
\newcommand{\FDM}{{\mathrm{FDM}}}
\newcommand{\VDM}{{\mathrm{VDM}}}
\newcommand{\SM}{{\mathrm{SM}}}

\newcommand{\GeV}{\mathrm{GeV}}
\newcommand{\TeV}{\mathrm{TeV}}

\newcommand{\frules}{{\sc Feyn\-Rules }}

\preprint{KIAS-P26093}

\title{\boldmath Spin-discriminating prospects of Higgs portal dark matter at future muon colliders: Beyond the single-component WIMP scenario}

\author{Jinheung Kim$^b$, Xu Deng$^a$, Jeong Han Kim$^c$, Pyungwon Ko$^b$, Jinmian Li$^a$}
\affiliation{$^a$ College of Physics, Sichuan University, Chengdu 610065, China}
\affiliation{$^b$ Quantum Universe Center,
Korea Institute for Advanced Study, Seoul 02455, Korea}
\affiliation{$^c$ Department of Physics, Chungbuk National University, Cheongju, Chungbuk 28644, Korea}

\emailAdd{jhkim1216@kias.re.kr}
\emailAdd{xud119265@gmail.com}
\emailAdd{jeonghan.kim@cbu.ac.kr}
\emailAdd{pko@kias.re.kr}
\emailAdd{jmli@scu.edu.cn}

\abstract{
Single-component models of weakly interacting massive particle (WIMP)
dark matter (DM) are stringently constrained by direct detection experiments and the observed DM relic density.
These constraints can be partly relaxed or completely avoided if the dark sector has a richer structure beyond the single-component DM model.
To illustrate this possibility, we introduce two non-minimal models that are renormalizable and gauge invariant, and discuss how they can evade these constraints. We then show that, from the viewpoint of collider phenomenology, these models can be described by minimal Higgs portal models with a smaller set of interactions. Based on this description, we investigate whether the spin of DM can be discriminated at a future muon collider. Such a measurement can provide information about the particle content and interaction structure of the underlying dark sector model.
We consider Higgs portal DM pair production in association with two muons through off-shell mediators at a $10~{\rm TeV}$ muon collider. The fermionic and vector DM models have different dependences on the invariant mass of the off-shell mediator, leading to different distributions of the recoil mass reconstructed from the muons.
We employ a neural network to suppress the Standard Model backgrounds, and perform a statistical analysis based on a binned log-likelihood ratio of the recoil-mass distribution.
For a heavy mediator with a mass in the range $3~{\rm TeV}\lesssim m_H\lesssim10~{\rm TeV}$, a $10~{\rm TeV}$ muon collider with an integrated luminosity of $10~{\rm ab}^{-1}$ can discriminate between the two models at the $2\sigma$ level for a portal mixing angle $\sin\alpha\gtrsim0.11$--$0.15$ when the fermion DM portal coupling is $g_\psi=1$, and $\sin\alpha\gtrsim0.05$ when $g_\psi=3$.
}

\begin{document}
\maketitle
\flushbottom

\section{Introduction}
\label{sec:intro}
The existence of dark matter (DM) has been firmly established by a wealth of astrophysical and cosmological observations, including galaxy rotation curves~\cite{Corbelli:1999af}, the cosmic microwave background anisotropy~\cite{Planck:2015fie}, and gravitational lensing in galaxy clusters~\cite{Clowe:2003tk}. Although its gravitational influence is clear, its particle identity remains unknown. The next step is to determine its mass, spin, and interactions, so that we can embed it within a more complete theory of particle physics.
Despite extensive efforts, non-collider searches for DM and other dark sector particles have yet to make a conclusive discovery. Direct detection experiments have placed increasingly stringent limits on scattering of weakly interacting massive particles (WIMPs)~\cite{Schumann:2019eaa,Cooley:2022ufh}, while indirect searches for DM annihilation products have reported intriguing excesses~\cite{Daylan:2014rsa,AMS:2016oqu,DAMPE:2017fbg}, which are not conclusive given the size of astrophysical systematic uncertainties.

In the simplest set-up, the same interaction between DM and standard model (SM) particles controls both the annihilation rate that determines the relic abundance and the scattering rate probed by direct detection experiments~\cite{Arcadi:2017kky}. Typically, it is difficult to satisfy both requirements because a small DM--SM interaction can lead to an excessive thermal relic abundance, while a large DM--SM coupling can be excluded by direct detection experiments.
Models with a richer dark sector can relax this tension. Additional dark-sector particles can open new annihilation or co-annihilation channels that determine the relic abundance while providing an additional handle to suppress the direct-detection rate (see Refs.~\cite{Strassler:2006im,Hur:2007uz,Zurek:2008qg,Profumo:2009tb,Ko:2010at,Hur:2011sv,Aoki:2012ub,Aoki:2013gzs,Kajiyama:2013rla,Baek:2013dwa,Ko:2014bka,Dienes:2014via,Ko:2016fcd,Arcadi:2016kmk,Ahmed:2017dbb,Yaguna:2019cvp,Choi:2021yps,Ho:2022erb,Belanger:2022esk,Khan:2023uii,Khan:2024biq} for various model-building approaches and phenomenological studies).
Let us note that boosted DM scenarios can be realized generically in multi-component DM models~\cite{Belanger:2011ww,Agashe:2014yua,Kopp:2015bfa,
Aoki:2018gjf,Kamada:2021muh,Kim:2023onk,Kim:2024ltz}. We now illustrate with two examples how a richer dark sector relaxes the DM constraints.

The first example is a fermion--vector two-component DM model~\cite{Pospelov:2007mp, Khan:2023uii}. The dark sector contains a dark fermion $\psi$, a dark photon $X_\mu$ associated with a dark $U(1)$ gauge symmetry, and a complex dark Higgs $\phi_D$. Both $\psi$ and $X_\mu$ are DM candidates with the mass hierarchy $m_\psi > m_X$. The gauge kinetic mixing between the dark $U(1)$ and the SM hypercharge is set to zero.\footnote{
The kinetic mixing parameter need not be exactly zero. It can be small enough that $X_\mu$ decays outside the detector, or that $X_\mu$ is long-lived enough to constitute part of the present-day DM.} The dark fermion $\psi$ has no direct coupling to SM particles, and its relic abundance is determined by the annihilation process $\psi\bar{\psi}\to X^\mu X_\mu$. The model parameters can be chosen such that $\psi$ accounts for most of the observed DM abundance, while $X_\mu$ forms a subdominant component. Direct detection experiments can probe the scattering of $X_\mu$ off SM particles through the Higgs portal, but the expected rate is reduced by the small fraction $\Omega_X/\Omega_{\rm DM}$. At colliders, the $X_\mu$ DM can be pair-produced through the Higgs portal, while the production of $\psi$ is negligible.

The second example is a two-fermion model with a DM impostor at colliders~\cite{Ko2026}. The dark sector contains two dark fermions $\psi_1$ and $\psi_2$, a dark photon $X_\mu$, and a complex dark Higgs field $\phi_D$. The off-diagonal interaction $\phi_D\bar{\psi}_1\psi_2+\mathrm{h.c.}$ mixes the two fermions after $\phi_D$ develops a vacuum expectation value (VEV), giving the lighter and heavier mass eigenstates $\psi_l$ and $\psi_h$, respectively, with $\psi_l$ being the stable DM candidate. Mixing between $\phi_D$ and the SM Higgs boson gives the SM-like Higgs boson $h$ and a heavier scalar $H$.
We consider $m_X<m_{\psi_l}<m_{\psi_h}$ and a compressed mass spectrum satisfying $\Delta m_\psi\equiv m_{\psi_h}-m_{\psi_l}<\min\{m_X,m_h\}$. The relic abundance of $\psi_l$ is mainly determined by the annihilation process $\psi_l\bar{\psi}_l\to X^\mu X_\mu$. The dark photon subsequently decays into SM particles through a small kinetic mixing.
The diagonal interaction $h\bar{\psi}_l\psi_l$ is suppressed by the small dark fermion mixing angle.
The elastic scattering process $\psi_l\,\mathrm{SM}\to\psi_l\,\mathrm{SM}$ through the Higgs portal is therefore suppressed.
The inelastic process $\psi_l\,\mathrm{SM}\to\psi_h\,\mathrm{SM}$ is kinematically suppressed by the mass splitting. Consequently, the model can evade the direct-detection constraints.
At colliders, the $\psi_l\bar{\psi}_h+\bar{\psi}_l\psi_h$ final state can be produced through the Higgs portal.
The heavier state $\psi_h$ decays through off-shell processes such as $\psi_h\to\psi_l\; X_\mu^*/h^*\to\psi_l+\mathrm{SM}\,\mathrm{SM}$ and can be sufficiently long-lived to escape the detector. It then appears as a missing-energy signal and acts as a DM impostor.

Extending the minimal WIMP scenario to a richer dark sector relaxes DM constraints, but it also greatly enlarges the model space. Collider searches can help constrain this model space by probing the masses, spins, and interaction strengths of DM and other dark-sector particles under controlled experimental conditions.
In particular, a spin measurement can provide information about the particle content and symmetries of the dark sector.

Searches for DM at high-energy colliders have evolved through three main theoretical approaches. In the early stages, dark matter effective field theories (DM EFTs) provided a useful starting point~\cite{Goodman:2010yf,Goodman:2010ku,Duch:2014xda,Cotta:2012nj,
Crivellin:2015wva,Belyaev:2016pxe}.
However, this approach suffers from a generic limitation when the momentum transfer becomes comparable to or exceeds the mass of the underlying mediator. Besides the violation of perturbative
unitarity at high energies (particularly for fermionic or vector DM), neglecting explicit mediator propagator effects distorts both the production rates and kinematic distributions. Depending on the mediator mass and kinematic regime, an EFT interpretation can either underestimate the new-physics scale (due to missing
resonant enhancement) or overestimate it (due to softer
missing-energy spectra or unphysical high-energy growth)~\cite{Buchmueller:2013dya}.
This issue is especially relevant at hadron colliders, where the partonic center-of-mass energy varies from event to event and can extend beyond the regime of validity of the EFT. This problem does not arise in renormalizable and gauge-invariant models that respect unitarity.

This limitation was recognized early on, and a natural remedy was proposed: replacing the nonrenormalizable contact interactions between SM particles and DM with explicit mediator exchanges, whose propagators introduce the appropriate momentum dependence~\cite{Buchmueller:2013dya,Busoni:2013lha,Busoni:2014sya,Busoni:2014haa,Abdallah:2014hon,Bell:2015sza,Baek:2015lna,Abdallah:2015ter,Arcadi:2017kky}. This development is analogous to the historical transition from Fermi's four-fermion theory of weak interactions to the intermediate vector boson theory involving the charged weak gauge bosons ($W^\pm$).
However, introducing explicit mediators does not, by itself, resolve all the theoretical consistency issues. In particular, the importance of imposing the full SM gauge symmetry, $SU(2)_L \times U(1)_Y$, was not fully appreciated in the early development of simplified DM models.
Since SM fermions are chiral and their left- and right-handed components transform differently under the electroweak gauge group, their interactions with mediators must be constructed consistently with these gauge transformation properties. Depending on the mediator's quantum numbers, this may require distinct mediator fields or appropriately constrained couplings to left- and right-handed fermions \cite{Baek:2015lna,Ko:2016zxg}.

The importance of full electroweak gauge invariance was recognized independently in the context of $q\bar q \to W^\pm + \slashed{E}_T$~\cite{Bell:2015sza} and in the $s$-channel scalar mediators~\cite{Baek:2015lna}. In particular, for Higgs-portal scenarios involving the SM Higgs boson and an additional singlet scalar, some of the present authors systematically
investigated the phenomenological importance of interference between the SM-like Higgs and the dark Higgs bosons~\cite{Baek:2015lna,Ko:2016ybp,Kamon:2017yfx,Ko:2018mew}. Furthermore, Ref.~\cite{Ko:2016zxg} presented the most general Lagrangian for Dirac fermion DM and colored scalar $t$-channel
mediators consistent with the full SM gauge symmetry within the framework considered there. Then, DM with spin-0, 1 and also $s=1/2$ Majorana fermion DM were included in the
$t$-channel mediator models, and the next-to-leading-order (NLO) QCD corrections were incorporated into the phenomenological analysis  \cite{Arina:2020udz}.
These developments provided a theoretical foundation for
benchmark models involving $t$-channel mediators \cite{Arina:2025zpi}.

Summarizing, at the current and multi-TeV energies of
future colliders, the DM effective field theory or naive
mediator models can be insufficient because the mediator should
be included explicitly and with full SM gauge symmetries.\footnote{By the same token, dark gauge symmetry can
play a crucial role not only in ensuring DM stability or
longevity, but also in shaping the collider phenomenology of
dark matter.}
We therefore will rely on renormalizable models that respect
the full gauge symmetry of the SM~\cite{Baek:2011aa,Baek:2012uj,Baek:2012se,Kahlhoefer:2015bea,Bell:2015sza,Baek:2015lna,Englert:2016joy,Albert:2016osu,Bell:2016ekl,Baek:2017vzd,Kamon:2017yfx,LHCDarkMatterWorkingGroup:2018ufk}. Higgs portal DM models can accommodate DM candidates with different spins and serve as good proxies for the more complex models discussed above.

For a scalar DM (SDM) candidate, a portal with the SM Higgs alone is sufficient. For fermionic (FDM) or vector DM (VDM), gauge invariance requires an additional singlet mediator that mixes with the Higgs by an angle $\sin\alpha$, yielding mass eigenstates $h$ (SM-like) and $H$ (mostly singlet). Their presence leads to characteristic changes in production rates and kinematic distributions compared with the SDM scenario. Therefore, identifying the DM spin amounts to testing the gauge-invariant completion of the dark sector beyond the SM.
Many Large Hadron Collider (LHC) studies~\cite{Haisch:2013fla,Haisch:2016gry,Haisch:2013ata,Buckley:2014fba,Harris:2014hga,
Haisch:2015ioa,Backovic:2015soa,Buckley:2015ctj} aim to determine the spin, CP nature, and coupling structures of the dark-sector mediators. However, when DM particles are produced via the decay of an on-shell mediator, the visible final states typically retain little information about the spin of the DM particle itself.
This motivates the study of production modes and kinematic observables that are directly sensitive to the properties of
the DM particle.

Prior works have examined DM spin discrimination in Higgs-portal scenarios at both future lepton and hadron colliders.\footnote{For DM spin discrimination in other setups, see Refs.~\cite{Belyaev:2021ngh,Bae:2017ebe}.}
At the International Linear Collider (ILC)~\cite{Fujii:2017ekh,Fujii:2017vwa,Bambade:2019fyw}, the off-shell Higgs-strahlung channel, $e^+e^- \rightarrow Z + h^*/H^*(\rightarrow \chi\chi)$, where $\chi$ denotes a generic DM particle, allows separation of the SDM scenario from FDM and VDM models for light mediator masses ($m_H \lesssim 300$ GeV) and DM masses $\mathcal{O}(10)~{\rm GeV}$ with $\mathcal{O}(1)~{\rm ab}^{-1}$ of integrated luminosity by using recoil-mass shapes and differences in event rates~\cite{Ko:2016xwd,Kamon:2017yfx,Azevedo:2018oxv,Grzadkowski:2020frj}. However, FDM versus VDM separation is difficult unless the DM-mediator coupling $g$ is near the perturbative limit.
At a $100~\TeV$ $pp$ collider~\cite{Mangano:2016jyj,Tang:2015qga}, the $t\bar{t} + h^*/H^*(\rightarrow \chi\chi)$ channel provides complementary sensitivity~\cite{Dutta:2017sod}. Using missing transverse energy $\slashed{E}_T$ and lepton angular distributions, this study indicates that FDM-VDM discrimination is feasible for mediator masses up to $m_H \simeq 500$ GeV for $g=3$ with $\mathcal{O}(10)~{\rm ab}^{-1}$, if systematics are controlled at the sub-percent level. For $g=1$, it is possible only for $m_H \lesssim 300$ GeV.
The task becomes challenging for heavier mediators and a smaller coupling $g$.

In this paper, we extend these investigations to a future multi-TeV muon collider~\cite{AlAli:2021let, Franceschini:2021aqd, MuonCollider:2022ded, MuonCollider:2022glg, Aime:2022flm, MuonCollider:2022xlm, Black:2022cth, Accettura:2023ked}. A muon collider uniquely combines the key advantages of both electron-positron and proton-proton colliders. As a lepton collider, it provides a clean and well-defined initial state that enables precise use of final-state kinematics that are crucial for DM spin discrimination.
The large muon mass suppresses synchrotron radiation, so a circular muon collider can reach multi-TeV center-of-mass energies $\sqrt{s}$ in a compact and energy-efficient configuration. At these energies vector boson fusion (VBF) is favored, and we therefore focus on the off-shell channel, $\mu^+ \mu^- \rightarrow \mu^+ \mu^- + h^*/H^*(\rightarrow \chi\chi)$. The VBF cross section grows with energy approximately as $\ln^2\!(s/M_Z^2)$~\cite{Costantini:2020stv,Delahaye:2019omf}, where $M_Z$ denotes the SM $Z$  boson mass.
With a well-defined initial state and the precisely measured four-momenta of the final state muons, we can reconstruct the invariant mass of the invisible DM pair. To enhance the separation between signal and background, we train a simple neural network (NN) and use its output together with basic kinematic selections. Including the relevant backgrounds, we perform a binned log-likelihood analysis based on the reconstructed invisible DM mass to test the FDM vs VDM hypotheses. Within Higgs portal models, we scrutinize the parameter space that allows separation, characterized by the mixing angle $\sin\alpha$, the mediator mass $m_H$, and the DM coupling $g$.

The paper is organized as follows. In \cref{sec:models}, we discuss the minimal Higgs portal models and the non-minimal models. The production of DM in the Higgs portal models at a muon collider is discussed in \cref{sec:production}, and the background processes and the preselection cuts are described in \cref{sec:presel}. In \cref{sec:analysis}, we present the data representation and the NN architecture, and we give the corresponding results in \cref{sec:result}. In \cref{sec:conclusion}, we draw our conclusions.

\section{Higgs Portal Models}
\label{sec:models}

As discussed in \cref{sec:intro}, the minimal models suffer from stringent constraints from direct detection experiments and the DM relic density condition. These constraints can be evaded, however, by introducing a more elaborate dark sector. Even in such extended constructions, only a small number of states are produced at colliders, and the resulting signatures can be well approximated by those of the minimal Higgs portal models. In this section, we introduce the minimal Higgs portal models for various DM spins and show that each of the non-minimal models evading the DM constraints can be mapped onto one of these minimal setups.

\subsection{Minimal Models}
\label{sec:HPM}

The minimal Higgs portal models, which respect the SM gauge symmetry and renormalizability, can accommodate DM candidates with different spins. These setups have been discussed in Refs.~\cite{Baek:2011aa, Baek:2012se, Ko:2016xwd, Kamon:2017yfx, Dutta:2017sod}, and here we describe the common features of the Higgs portal models and the interaction Lagrangians relevant for collider phenomenology.

In Higgs portal models, there are two distinct sectors: the SM sector and the dark sector. The fields in each sector are singlets under the gauge group of the other, which forbids direct renormalizable interactions between them. However, if the dark sector contains a dark Higgs field $\phid$, a mixing term between the SM Higgs doublet $\Phi$ and $\phid$ can arise in the scalar potential, providing a connection between the two sectors. Here, $\phid$ can be real or complex depending on the specific realization of the model.
The Lagrangian is given by
\begin{equation}
  \calL = \calL_\mathrm{SM} + \calL_\mathrm{DS} - V(\phid,\Phi),
\end{equation}
where $\calL_{\mathrm{SM}}$ ($\calL_{\mathrm{DS}}$) is the SM (dark-sector) Lagrangian and $V(\phid,\Phi)$ is the scalar potential. The detailed form of the scalar sector depends on the nature of the dark scalar field. The scalar fields are expanded around their VEVs as
\begin{equation}
\Phi =
\begin{pmatrix}
G^+ \\
\frac{1}{\sqrt{2}}(v_h+h_\mathrm{SM}+iG^0)
\end{pmatrix},
\quad
\phid = \frac{1}{\sqrt{2}}(v_D+h_D+iG_D),
\end{equation}
where $v_h$ and $v_D$ are the VEVs of $\Phi$ and $\phid$, respectively, and
$G^\pm$, $G^0$, and $G_D$ are the corresponding Nambu--Goldstone bosons (NGBs).
For a real $\phid$, the corresponding expansion is $\phid=v_D+h_D$.

The neutral scalar fields mix as
\begin{equation}\label{eq:mixing_matrix}
\begin{pmatrix}h \\ H \end{pmatrix} =
\begin{pmatrix} \cos \alpha & -\sin \alpha \\ \sin\alpha & \cos\alpha \end{pmatrix}
\begin{pmatrix} h_\mathrm{SM} \\ h_D \end{pmatrix},
\end{equation}
where $h$ and $H$ are the mass eigenstates. In this work, $h$ is identified as the SM-like Higgs boson with $m_h = 125\;\mathrm{GeV}$, and we focus on the regime $m_H > m_h$, where $H$ is the heavier Higgs boson that has not yet been observed. The mixing angle is parametrized by $\sin\alpha$.
Current Higgs precision measurements at the LHC~\cite{ATLAS:2022vkf, CMS:2022dwd, ATLAS:2022ndd, CMS:2023vtj} imply a bound on the mixing angle of $|\sin\alpha| \lesssim 0.28$~\cite{Lewis:2024yvj}. Through the same Higgs coupling measurements, the HL-LHC is projected to probe the mixing angle down to $|\sin\alpha| \sim 0.18$ at $95\%$ CL~\cite{EuropeanStrategyforParticlePhysicsPreparatoryGroup:2019qin, Accettura:2023ked}, and a $3~\TeV$ and a $10~\TeV$ muon collider down to $|\sin\alpha| \sim 0.1$ and $0.05$, respectively~\cite{Accettura:2023ked}.

In the SDM case, $\phid$ is taken to be a real dark scalar and serves as the DM candidate. It is assumed to be odd under an unbroken $Z_2$ symmetry, which requires $v_D=0$ and prevents $\phid$ from mixing with the SM Higgs boson. With $\phid=h_D$, the interaction Lagrangian is given by
\begin{equation}
\mathcal{L}^{\text{int}}_{\text{SDM}}
=
-h_\mathrm{SM}
\left(
\sum_{f_{\rm SM}}
\frac{m_{f_{\rm SM}}}{v_h}\bar{f}_{\rm SM}f_{\rm SM}
-\frac{2m_W^2}{v_h}W^+_\mu W^{-\mu}
-\frac{m_Z^2}{v_h}Z_\mu Z^\mu
\right)
-\lambda_{\Phi\phi_D}v_h\,h_\mathrm{SM}h_D^2,
\label{eq:lsdm}
\end{equation}
where $f_\mathrm{SM}$ runs over all SM fermions, and $\lambda_{\Phi\phi_D}$ is the portal coupling in the scalar potential.

In the FDM and VDM Higgs portal models, a fermion $\psi$ and a vector boson
$X_\mu$ are introduced as DM candidates, respectively. The dark scalar field
$\phid$ is taken to be real in the FDM case and complex in the VDM case.
In the minimal FDM setup, $\psi$ is odd under a $Z_2$ symmetry, while $\phid$
and the SM fields are even. The Yukawa interaction
$-g_\psi\phid\bar{\psi}\psi$ then provides the coupling between $\psi$ and
$\phid$. In the VDM case, $\phid$ is charged under a dark $U(1)_D$ gauge
symmetry, and $X_\mu$ is the corresponding gauge boson. The gauge kinetic term
$|D_\mu\phi_D|^2 \supset \frac{1}{2}g_X m_X\, h_D X_\mu X^\mu + \cdots$ provides the coupling between $X_\mu$ and the dark Higgs field, where $g_X$ is normalized such that $m_X=g_Xv_D/2$.
After the Higgs fields mix as defined in \cref{eq:mixing_matrix}, the interaction Lagrangians are given by
\begin{align}
\mathcal{L}^{\text{int}}_{\text{FDM}} &= - \left(h \cos \alpha + H \sin \alpha \right) \left( \sum_{f_{\rm SM}} \frac{m_{f_{\rm SM}}}{v_h} \bar{f}_{\rm SM} f_{\rm SM}
- \frac{2m^2_W}{v_h} W^+_\mu W^{-\mu} - \frac{m_Z^2}{v_h} Z_\mu Z^\mu  \right) \nonumber \\
     &\quad + g_\psi \left(h \sin \alpha - H \cos \alpha \right) \bar{\psi} \psi, \label{eq:lfdm} \\
\mathcal{L}^{\text{int}}_{\text{VDM}} &= - \left(h \cos \alpha + H \sin \alpha \right) \left( \sum_{f_{\rm SM}} \frac{m_{f_{\rm SM}}}{v_h} \bar{f}_{\rm SM} f_{\rm SM}
- \frac{2m^2_W}{v_h} W^+_\mu W^{-\mu} - \frac{m_Z^2}{v_h} Z_\mu Z^\mu  \right) \nonumber \\
     &\quad - \frac{1}{2} g_{X} m_X \left(h \sin \alpha - H \cos \alpha \right) X_{\mu} X^{\mu}, \label{eq:lvdm}
\end{align}
where $g_\psi$ and $g_{X}$ are the portal couplings to the FDM and VDM fields, respectively.

\subsection{Non-Minimal Models}
\label{sec:nonminimal}
In this subsection, we introduce two non-minimal Higgs portal models that can evade the stringent DM constraints from relic density and direct detection. We then show that, from a collider phenomenology perspective, the minimal Higgs portal model serves as a good approximation of each.

\subsubsection{Fermion--Vector Two-Component DM}
\label{sec:model1}

The first model we consider is that of Refs.~\cite{Pospelov:2007mp,Khan:2023uii}. In this model, the dark sector contains a dark fermion $\psi$ and a complex dark scalar field $\phid$, both charged under a $U(1)_D$ gauge symmetry, as well as the corresponding dark gauge boson $X_\mu$. Both $\psi$ and $X_\mu$ are DM candidates with the mass hierarchy $m_\psi > m_X$.
The Lagrangian is given by \footnote{Ref.~\cite{Khan:2023uii} adopts the $(-,+,+,+)$ metric signature, whereas we use $(+,-,-,-)$ throughout this work. The Lagrangian here is written in our convention.}
\begin{equation}
    \calL = \calL_\SM + \bar{\psi}(i\gamma^\mu D_\mu - M_\psi)\psi -\frac{1}{4}X_{\mu\nu}X^{\mu\nu} + |D_\mu\phi_D|^2 + |D_\mu\Phi|^2 - V(\phi_D,\Phi),
\end{equation}
where $\calL_\SM$ is the SM Lagrangian excluding the SM Higgs sector, and $\Phi$ is the SM Higgs doublet. The dark-sector covariant derivative is defined as
$D_\mu A=(\partial_\mu-i g_D n_A X_\mu)A$ for $A=\{\psi,\phi_D\}$, where $g_D$ is the $U(1)_D$ gauge coupling and $n_A$ is the $U(1)_D$ charge of $A$.
We impose dark charge-conjugation invariance~\cite{Ahmed:2017dbb}, which forbids gauge kinetic mixing between the dark $U(1)_D$ and the SM hypercharge $U(1)_Y$.
After $U(1)_D$ symmetry breaking and Higgs mixing as defined in \cref{eq:mixing_matrix}, the collider-relevant Lagrangian becomes
\begin{equation}\label{eq:ex1_lag_col}
    \calL \supset (h\cos\alpha + H\sin\alpha)(\text{SM particles}) - g_D n_{\phi_D} m_X (h\sin\alpha - H\cos\alpha)\,X_\mu X^\mu + g_D n_\psi\,\bar{\psi}\gamma^\mu X_{\mu}\psi.
\end{equation}

For a sufficiently large charge $n_\psi\gtrsim1$, the relic abundance of $\psi$ is determined by the annihilation process $\psi\bar{\psi}\to X^\mu X_\mu$, which efficiently reduces the $\psi$ abundance and prevents its overproduction. The relic abundance of $X_\mu$ is determined by $X^\mu X_\mu\to\mathrm{SM}\,\mathrm{SM}$ annihilation through the Higgs portal. The model contains allowed parameter regions in which $\psi$ accounts for most of the observed DM abundance, while $X_\mu$ forms a subdominant component.
Since $\psi$ has no direct coupling to the SM particles, direct-detection experiments mainly probe the scattering of $X_\mu$ off SM particles through the Higgs portal. Although the corresponding scattering cross section can be sizable, the expected direct-detection rate is suppressed by the small fraction $\Omega_X/\Omega_{\rm DM}$. A detailed parameter scan of the DM-allowed region is beyond the scope of this work and can be found
in Ref.~\cite{Khan:2023uii}.

From the collider perspective, the dark fermion $\psi$ has no direct coupling to SM particles, which suppresses its collider production. In contrast, the Higgs portal directly produces $X^\mu X_\mu$. With vanishing gauge kinetic mixing, the produced $X_\mu$ particles are stable and give a missing-energy signature. Therefore, the last term in \cref{eq:ex1_lag_col} can be neglected at colliders, and the Lagrangian reduces to that of the VDM Higgs portal model in \cref{eq:lvdm}.

\subsubsection{Two-Fermion Model with a DM Impostor at Colliders}
\label{sec:model2}

The model introduced above assumes that the dark fermion does not couple to the dark Higgs boson. We now consider an extension in which the dark Higgs boson couples to the dark fermion. When the dark fermion and dark scalar both carry nonzero $U(1)_D$ charges, a gauge-invariant Yukawa-like coupling cannot be constructed with a single dark fermion. However, if an additional dark fermion with a different $U(1)_D$ charge is introduced, a gauge-invariant term of the form $\phid\bar{\psi}_1\psi_2$ becomes possible.

In this model, the dark sector contains two dark fermions $\psi_1$ and $\psi_2$ with $m_{\psi_2}>m_{\psi_1}$, a dark photon $X_\mu$, and a complex dark scalar $\phid$. We assign the $U(1)_D$ charges $q_D$, $-3q_D$, and $4q_D$ to $\psi_1$, $\psi_2$, and $\phid$, respectively. The Lagrangian is then given by~\cite{Ko2026}
\begin{align}
\calL ={}&
\calL_\SM
+ |D_\mu\Phi|^2
+ |D_\mu\phid|^2
- V(\Phi,\phid)
-\frac{1}{4}X_{\mu\nu}X^{\mu\nu}
-\frac{\epsilon}{2}B_{\mu\nu}X^{\mu\nu}
\nonumber\\
&+
\sum_{i=1,2}
\bar{\psi}_i
\left(i\gamma^\mu D_\mu-m_{\psi_i}\right)\psi_i
-
\left[
y_s\bar{\psi}_1\phid\psi_2+\mathrm{h.c.}
\right],
\end{align}
where $B_{\mu\nu}$ and $X_{\mu\nu}$ are the field-strength tensors of $U(1)_Y$ and $U(1)_D$, respectively, and $\epsilon$ is the gauge kinetic mixing parameter. The dark-sector covariant derivative is defined as $D_\mu A=(\partial_\mu-i g_D q_A X_\mu)A$ for $A=\{\psi_1,\psi_2,\phid\}$, where $g_D$ is the $U(1)_D$ gauge coupling and $q_A$ is the $U(1)_D$ charge of the field $A$.

After $\phid$ develops a VEV, the Yukawa interaction generates an off-diagonal fermion mass term that mixes the gauge eigenstates $\psi_1$ and $\psi_2$. We denote the resulting lighter and heavier mass eigenstates by $\psi_l$ and $\psi_h$, respectively, with mixing angle $\sin 2\theta_\psi
=\sqrt{2}y_s v_D/\Delta m_\psi$ and $\Delta m_\psi\equiv m_{\psi_h}-m_{\psi_l}>0$. The lighter state $\psi_l$ is the stable DM candidate.

The diagonal interaction $h\bar{\psi}_l\psi_l$ has a coupling proportional to $y_s\sin\alpha\sin 2\theta_\psi$, while the off-diagonal interaction $h\bar{\psi}_l\psi_h$ has a coupling proportional to $y_s\sin\alpha\cos 2\theta_\psi$. The elastic scattering process $\psi_l\,\mathrm{SM}\to\psi_l\,\mathrm{SM}$ through the Higgs portal is therefore suppressed for a small fermion mixing angle $\sin\theta_\psi$. We take $\sin\theta_\psi$ to be sufficiently small that the resulting direct-detection rate can be neglected. The inelastic process $\psi_l\,\mathrm{SM}\to\psi_h\,\mathrm{SM}$ is kinematically suppressed when the mass splitting $\Delta m_\psi$ exceeds the kinetic energy available in direct-detection experiments.

We focus on the mass hierarchy $ m_X<m_{\psi_l}<m_{\psi_h}$ and $\Delta m_\psi <\min\{m_X,m_h\}$. The relic abundance of the stable fermion $\psi_l$ is mainly determined by the annihilation process $\psi_l\bar{\psi}_l\to X^\mu X_\mu$. The dark photon subsequently decays into SM particles through a small kinetic mixing.

In general, the heavier fermion can decay through
$\psi_h\to\psi_l X_\mu$, $\psi_h\to\psi_l h$, or
$\psi_h\to\psi_l H$. The first two on-shell decay channels are kinematically forbidden by the compressed mass spectrum assumed above. We take $H$ to be heavier than $h$, so the decay $\psi_h\to\psi_l H$ is also kinematically forbidden and will not be considered. The heavier fermion therefore decays through off-shell processes such as $\psi_h\to\psi_l \;X_\mu^*/h^*\to\psi_l+\mathrm{SM}\,\mathrm{SM}$.
These decays are suppressed by the off-shell propagators and the limited phase space. Therefore, $\psi_h$ can be long-lived.

At colliders, a $\psi_l\bar{\psi}_h+\bar{\psi}_l\psi_h$ pair can be produced through the Higgs portal. The production amplitude is proportional to
$y_s\sin\alpha\cos\alpha\cos 2\theta_\psi$. For a small fermion mixing angle, $\cos 2\theta_\psi\simeq1$, so the production rate is not suppressed. Thus, the Higgs portal can produce the $\psi_l\psi_h$ final state at an observable rate, while the compressed mass spectrum allows $\psi_h$ to escape the detector and appear as a missing-energy signal. We refer to $\psi_h$ as a DM impostor because it appears as an invisible particle at colliders even though it is not the stable DM particle.
The collider phenomenology of this model can be approximated by the FDM Higgs portal model described in \cref{eq:lfdm}, provided that the mass splitting is sufficiently small, $\Delta m_\psi \ll m_{\psi_l}$.

\subsection{Phenomenological Setup for Spin Discrimination}
\label{sec:setup}

The examples above show that non-minimal dark sector models can be approximated by the minimal Higgs portal models in collider searches. We therefore adopt the FDM and VDM Lagrangians defined in \cref{eq:lfdm,eq:lvdm} as our working models and focus on their collider phenomenology. In the following, we denote the DM particle of either model collectively by $\chi$, with $\chi=\psi$ for FDM and $\chi=X_\mu$ for VDM, and its mass by $m_\chi$.
The SDM scenario is not considered in this work. It contains only one mediator, $h$, whereas the FDM and VDM scenarios share the two-mediator structure of $h$ and $H$, so SDM can be discriminated from them more easily, as shown for future $e^+e^-$ colliders such as the ILC~\cite{Ko:2016xwd,Kamon:2017yfx,Azevedo:2018oxv,Grzadkowski:2020frj} and for a $100~\TeV$ $pp$ collider~\cite{Dutta:2017sod}.
In particular, we investigate whether the FDM and VDM scenarios can be distinguished at a future muon collider by probing the spin of the invisible particle.

For the FDM model, the relevant parameters are the portal coupling $g_\psi$, the mixing angle $\sin\alpha$, the FDM mass $m_\psi$, and the heavy scalar mass $m_H$. Our benchmark points are chosen to provide sufficient production rates while remaining consistent with current Higgs precision measurements. We therefore take $g_\psi = 1$ and $3$, $m_\psi = 150~\GeV$, and vary the mediator mass in the range $m_H \in [0.5, 10]~\TeV$.

For the VDM model, the relevant parameters are the dark gauge coupling $g_X$, the mixing angle $\sin\alpha$, the VDM mass $m_X$, and the heavy scalar mass $m_H$. The parameters $\sin\alpha$ and $m_H$ are kept identical to those in the FDM benchmarks. The VDM mass is set to $m_X = 150~\GeV$, equal to $m_\psi$, so that the invisible mass scale is the same in both scenarios. Throughout this work, the DM mass $m_\chi = m_\psi = m_X = 150~\GeV$ is treated as a benchmark assumption: it is taken to be known, and both the FDM and VDM hypotheses are evaluated at this mass. The remaining parameter $g_X$ governs the coupling between the scalar mediators and the VDM. Although it plays a role analogous to $g_\psi$ in the FDM model, the two couplings have different theoretical origins, a Yukawa coupling versus a gauge coupling, so there is no natural reason to identify them. Since our goal is to probe kinematic differences rather than overall rate differences, we instead choose $g_X$ such that the parton-level production cross section matches that of the FDM benchmark for each choice of $m_H$ and $\sin\alpha$. Any differences observed in our analysis can then be attributed to the DM spin and the resulting kinematic distributions.
We summarize the above benchmark parameters in Table~\ref{Tab:gX}.

\section{Higgs Portal DM Production at a Muon Collider}
\label{sec:production}
\begin{figure}[t!]
\begin{center}
\includegraphics[width=1\textwidth]{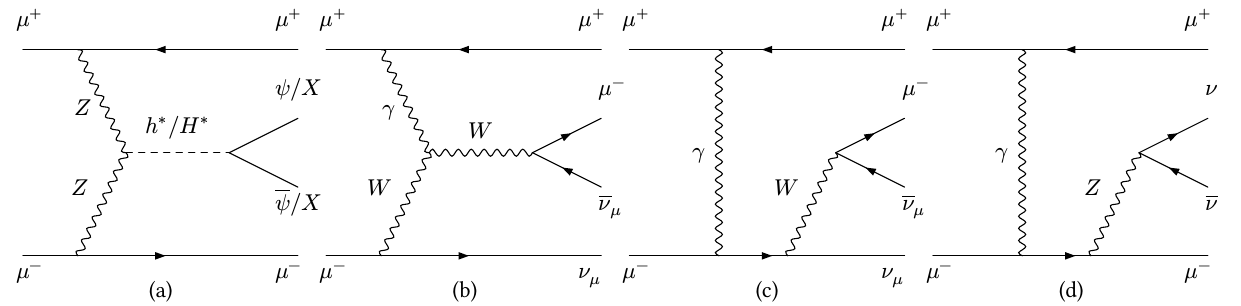}
\end{center}
\caption{Representative Feynman diagrams for VBF production of the signal (a) and the SM backgrounds (b)--(d) at a muon collider.}
\label{fig::diagram}
\end{figure}

At a multi-TeV muon collider, Higgs portal DM production is dominated by VBF, whose rate grows logarithmically with the center-of-mass energy, approximately as $\ln^2(s/M_Z^2)$~\cite{Costantini:2020stv}. We therefore focus on the VBF production channel,
\begin{equation}
\mu^+ \mu^- \rightarrow \mu^+ \mu^- + h^*/H^*(\rightarrow \psi\bar\psi \;\text{or}\; X^\mu X_\mu),
\label{eq:signal}
\end{equation}
where the off-shell contribution of the scalar mediators remains sizable in this energy regime for couplings $g_\psi, g_X \sim \mathcal{O}(1)$. The corresponding Feynman diagram is shown in \cref{fig::diagram}~(a).

The muons produced in VBF predominantly appear in the forward region, yielding large pseudorapidity $|\eta(\mu)|$~\cite{Ruhdorfer:2024dgz}. At a muon collider, a tungsten nozzle is foreseen around the beam pipe to shield beam-induced backgrounds, limiting the central detector coverage to $|\eta(\mu)| \lesssim 2.5$. Several studies have therefore proposed a forward muon detector beyond the nozzle, with muons traversing the shielding and being tagged out to $|\eta(\mu)| \lesssim 8$~\cite{Accettura:2023ked, Ruhdorfer:2023uea, Ruhdorfer:2024dgz, Li:2024joa, Bandyopadhyay:2024plc, InternationalMuonCollider:2024jyv}. In this study, we adopt this configuration and impose $|\eta(\mu)| \lesssim 8$ as the fiducial acceptance for tagged forward muons.

\begin{figure}[t!]
\begin{center}
    \includegraphics[width=1\linewidth]{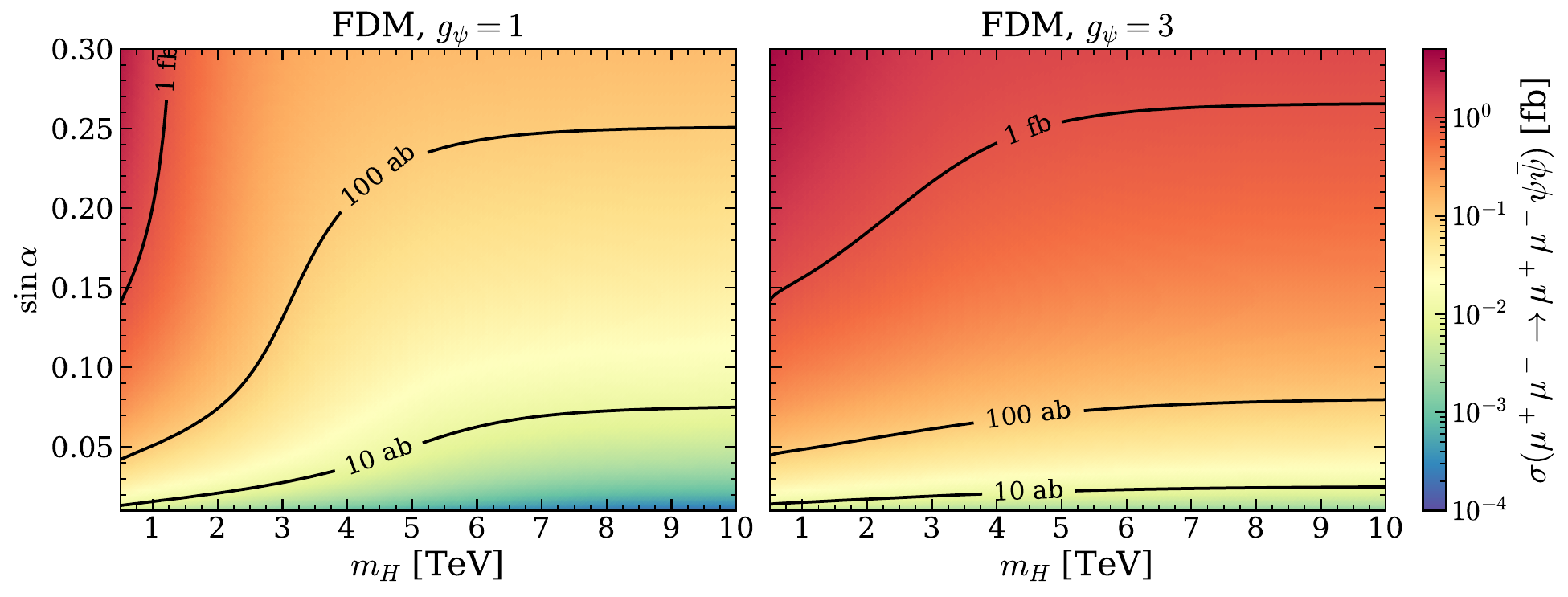}
\end{center}
\caption{VBF signal cross sections in the FDM scenario as functions of $m_H$ and $\sin\alpha$ for $g_\psi=1$ (left) and $g_\psi=3$ (right), with $m_\psi=150~\GeV$, at a $\sqrt{s}=10~\TeV$ muon collider. The parton-level cut $|\eta(\mu)|<8$ is applied. The black contours indicate cross sections of $10~\mathrm{ab}$, $100~\mathrm{ab}$, and $1~\mathrm{fb}$.\label{fig:cross_sections}}
\end{figure}

To calculate the signal cross section, we generate UFO model files~\cite{Degrande:2011ua} from the \frules~\cite{Alloul:2013bka} implementations of the models in \cref{eq:lfdm,eq:lvdm}. We then use {\sc MadGraph5\_aMC@NLO}~\cite{Alwall:2014hca,Hirschi:2015iia} v3.5.7 to compute parton-level cross sections for the signal process in \cref{eq:signal} at a center-of-mass energy of $\sqrt{s} = 10~\TeV$. \Cref{fig:cross_sections} shows the FDM signal cross section as a function of $m_H$ and $\sin\alpha$ for $g_\psi = 1$ (left) and $g_\psi = 3$ (right) with $m_\psi = 150~\GeV$, after imposing the forward-muon acceptance $|\eta(\mu)| < 8$ at the parton level. In this parameter space, the cross section ranges from below $1~\text{ab}$ up to $\mathcal{O}(1)~\text{fb}$. At fixed $m_H$, the cross section increases with $\sin\alpha$, reflecting the overall $\sin^2\alpha \cos^2\alpha$ dependence of the VBF signal in \cref{eq:lfdm}. At fixed $\sin\alpha$, the cross section decreases as $m_H$ increases, as the heavy mediator gradually decouples. For very large $m_H$, the $H$-exchange contribution becomes negligible and the rate is dominated by $h$-exchange, so the cross section saturates at an $m_H$-independent value. For the VDM case, as discussed in \cref{sec:setup}, we adjust $g_X$ so that the parton-level VBF production cross section matches the corresponding FDM cross section for each choice of $g_\psi$, $m_H$, and $\sin\alpha$.

\begin{table}[t!]
\centering
\small
\begin{tabular}{|c|c|c|c|c|c|c|c|c|c|} \hline
\multicolumn{10}{|c|}{$g_\psi=1$} \\ \hline
$m_{H}$ [TeV] & 1 & 2 & 3      & 4      & 5      & 6      & 7      & 8      & 9 \\ \hline
$\sigma_\FDM\; [\mathrm{fb}]$  &0.9903 & 0.3266 & 0.1513 & 0.0985 & 0.0797 & 0.0721 & 0.0686 & 0.0669 & 0.0660 \\ \hline
$g_X$ & 0.6285 & 0.3540 & 0.2932 & 0.2985 & 0.3252 & 0.3476 & 0.3597 & 0.3651 & 0.3676 \\ \noalign{\hrule height 1.2pt}
\multicolumn{10}{|c|}{$g_\psi=3$} \\ \hline
$m_{H}$ [TeV] & 1 & 2 & 3      & 4      & 5      & 6      & 7      & 8      & 9 \\ \hline
$\sigma_\FDM\; [\mathrm{fb}]$ &1.5989 & 1.1476 & 0.8783 & 0.7357 & 0.6629 & 0.6260 & 0.6071 & 0.5971 & 0.5917 \\ \hline
$g_X$ & 2.6316 & 1.6773 & 1.3425 & 1.2164 & 1.1661 & 1.1414 & 1.1279 & 1.1204 & 1.1161 \\ \hline
\end{tabular}
\caption{VBF signal cross sections at a $\sqrt{s}=10~\TeV$ muon collider after applying the parton-level cut $|\eta|<8$ for the FDM benchmarks with $m_\psi=150~\GeV$, $\sin\alpha=0.2$, and $g_\psi=1,3$. The corresponding gauge couplings $g_X$ in the VDM model are chosen such that the VDM signal cross section matches the FDM one for each mediator mass $m_H$.
\label{Tab:gX}}
\end{table}

We note that DM production via intermediate scalar mediators can be factorized into two steps: the production of a virtual intermediate scalar state, generically denoted $\phi^*$, with invariant mass $t \equiv \sqrt{p_{\phi^*}^2}$, followed by its decay into a DM pair. Here, $\phi^*$ does not represent an additional physical degree of freedom, but rather serves as a placeholder for the common scalar-mediator structure shared by the Higgs bosons $h$ and $H$. The total cross section is obtained by integrating over the virtual invariant mass $t$, from the kinematic threshold $t = 2m_\chi$ (with $\chi \in \{\psi, X_\mu\}$) up to the collider energy $\sqrt{s}$. Since the interactions of $h$ and $H$ with both SM and DM particles are identical up to factors of $\sin\alpha$, their production and decay can be expressed in a unified form, with the $\sin\alpha$ dependence factored out as overall prefactors. Schematically, the cross section takes the form
\begin{align}\label{eq:xsection}
    \sigma(\mu\mu \to \mu\mu + \chi\chi) =\;&
    \int_{2m_\chi}^{\sqrt{s}} dt \; \sigma(\mu\mu \to \mu\mu\phi^*; t)
    \left| \frac{1}{t^2 - m_h^2 + im_h\Gamma_h} - \frac{1}{t^2 - m_H^2 + im_H\Gamma_H} \right|^2
    \nonumber\\
    &\times \frac{2t^2}{\pi}\, \Gamma_{\phi^* \to \chi\chi}(t)\, \sin^2\alpha \cos^2\alpha.
\end{align}
Here, $\sigma(\mu\mu \to \mu\mu\phi^*; t)$ denotes the VBF production rate of a scalar state with invariant mass $t$, and $\Gamma_{\phi^* \to \chi\chi}(t)$ is the partial decay width of a virtual scalar with invariant mass $t$ into a DM pair. All $\sin\alpha$ dependences have been made explicit: neither $\sigma(\mu\mu \to \mu\mu\phi^*; t)$ nor $\Gamma_{\phi^* \to \chi\chi}(t)$ carries additional $\sin\alpha$ factors. The relative minus sign between the two propagators originates from the opposite signs of the $h$ and $H$ couplings to the DM (see \cref{eq:lfdm,eq:lvdm}) and leads to destructive interference between the two mediator contributions.

\cref{eq:xsection} provides a general expression applicable to both FDM and VDM scenarios. The distinction between the two cases enters solely through the decay factor $\Gamma_{\phi^* \to \chi\chi}(t)$, given by
\begin{align}
    \Gamma_{\phi^* \to \psi\bar\psi}(t) &= \frac{g_\psi^2 t}{8\pi}\,(1 - \tau_\psi)^{3/2}, \label{eq:gamma_fdm}\\
    \Gamma_{\phi^* \to X^\mu X_\mu}(t) &= \frac{g_X^2\, t^3}{512\pi m_X^2}\, \sqrt{1 - \tau_X}\,(4 - 4\tau_X + 3\tau_X^2), \label{eq:gamma_vdm}
\end{align}
where $\tau_\chi = 4m_\chi^2 / t^2$. In the limit $t \gg m_\chi$, we have $\tau_\chi \to 0$, so that $\Gamma_{\phi^* \to \psi\bar\psi} \propto t$ while $\Gamma_{\phi^* \to X^\mu X_\mu} \propto t^3$. Consequently, the VDM decay width enhances the contribution from the large-$t$ region more strongly than in the FDM case, leading to distinct kinematic distributions that form the basis of our spin-discrimination analysis.

\section{Backgrounds, Preselection, and Recoil Mass}
\label{sec:presel}

Our signal events contain two muons and large missing transverse momentum. The relevant SM background is the inclusive process $\mu^+\mu^- \to \mu^+\mu^-\nu\bar\nu$, which includes all contributing diagrams, such as $WW$, $ZZ$, and $\mu\mu Z$ production, as well as their interference.
We generate $5.76\times10^{7}$ events of this background with {\sc WHIZARD}~3.1.5~\cite{Kilian:2007gr,Moretti:2001zz} at $\sqrt{s} = 10~\TeV$. Its cross section agrees within $5\%$ with that of an independent {\sc MadGraph5\_aMC@NLO} sample, which is used to train the NN in \cref{sec:analysis}, and the kinematic distributions of the two samples, including the recoil mass, agree within a few percent. Parton-level events are passed to {\sc Pythia8}~\cite{Sjostrand:2014zea} to simulate final-state radiation, and detector effects are modeled with {\sc Delphes}~3.5.0~\cite{deFavereau:2013fsa} using the muon collider detector card. The missing transverse momentum is corrected to account for the reconstructed forward muons ($|\eta(\mu)| > 2.5$), which are excluded from its default calculation in {\sc Delphes}. After the detector simulation, we require events to satisfy the following preselection cuts, with distinct criteria for central and forward muons:
\begin{itemize}
    \item Central muons must satisfy $|\eta(\mu)| < 2.5$ and $p_T(\mu) > 20~\GeV$.
    \item Forward muons must satisfy $2.5 < |\eta(\mu)| < 8$ and $E(\mu) > 500~\GeV$~\cite{Ruhdorfer:2024dgz}.
    \item At least two muons of opposite charge (central or forward) are required.
    \item The missing transverse momentum must satisfy $p_T^{\rm miss} > 50~\GeV$.
\end{itemize}
The resulting cross sections for several signal benchmarks and the background are summarized in \cref{tab:Basiccut}. The selection efficiency for the background is $0.48$, while the signal selection efficiencies range from $0.75$ to $0.80$ with only weak dependence on the benchmark choice.
The resulting samples form the basis of the subsequent NN-based analysis in \cref{sec:analysis}.

\begin{table}[t]
\centering
\begin{tabular}{lc|cc|cc}
\toprule
 & BGD & FDM1 & VDM1 & FDM5 & VDM5 \\
\midrule
Parton-level cross section [fb]
& $2041$
& \multicolumn{2}{|c|}{$0.9903$}
& \multicolumn{2}{c}{$0.0797$} \\
\midrule
Detector-level cross section [fb]
& $987.8$
& $0.7877$
& $0.7887$
& $0.0626$
& $0.0598$ \\
\bottomrule
\end{tabular}
\caption{Parton-level and detector-level cross sections for the SM background and signal benchmarks at a $\sqrt{s}=10~\TeV$ muon collider. The parton-level cross sections include the cut $|\eta(\mu)|<8$. The detector-level cross sections are obtained after requiring at least two muons (central or forward) and $p_T^{\rm miss}>50~\GeV$. FDM1 and VDM1 correspond to $m_H=1~\TeV$, and FDM5 and VDM5 correspond to $m_H=5~\TeV$. All benchmarks use $m_\psi=m_X=150~\GeV$, $\sin\alpha=0.2$, and $g_\psi=1$. The VDM couplings $g_X$ are chosen such that the FDM and VDM parton-level cross sections are the same.}
\label{tab:Basiccut}
\end{table}

\begin{figure}[htbp]
\begin{center}
\includegraphics[width=\textwidth]{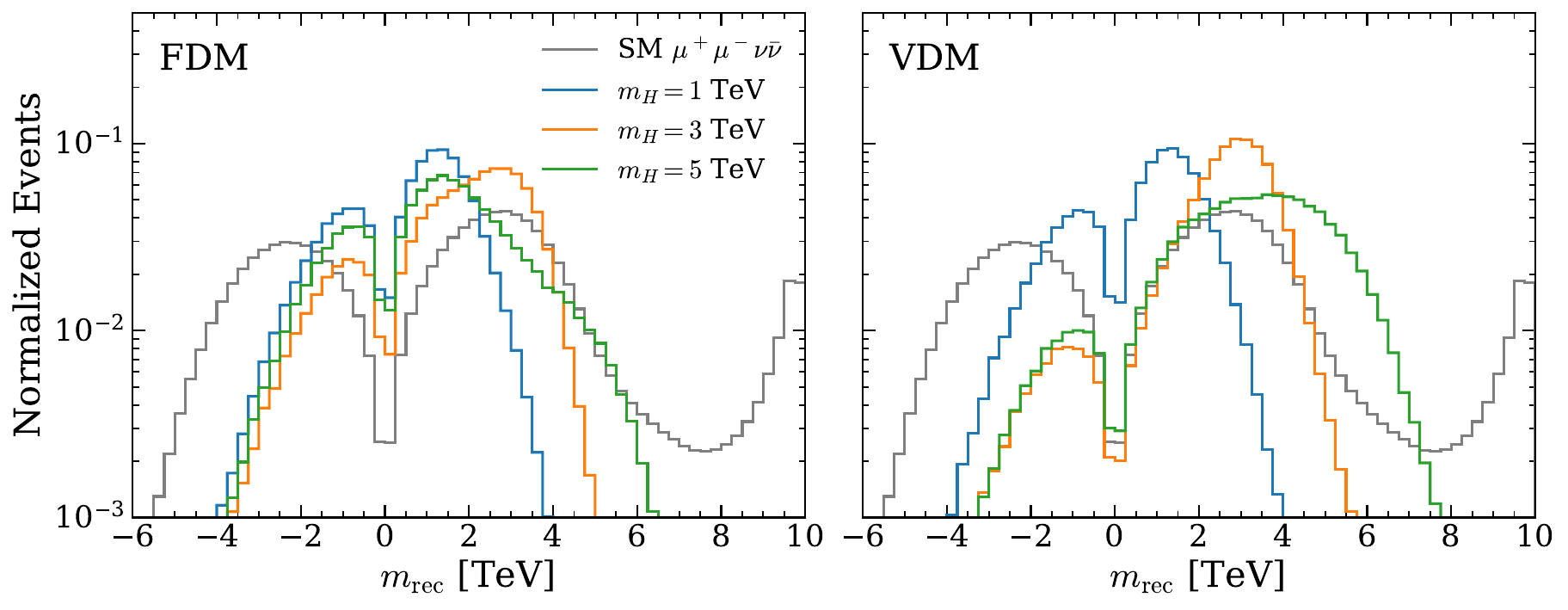}
\end{center}
\caption{The $\mrec$ distributions after detector simulation and preselection cuts for the FDM (left) and VDM (right) signals with mediator masses $m_H = 1$ (blue), $3$ (orange), and $5~\TeV$ (green). The DM mass and mixing angle are fixed to $m_\psi = m_X = 150~\GeV$ and $\sin\alpha = 0.2$, with $g_\psi = 1$ for FDM and $g_X$ chosen to match the parton-level FDM cross section. The SM background ($\mu^+\mu^- \to \mu^+\mu^- + \nu\bar\nu$) is shown as a gray solid line.}
\label{fig::kin_dist}
\end{figure}

We now turn to the kinematic distributions of the signal and background. In \cref{eq:xsection}, the integration variable $t$ represents the virtual invariant mass of the scalar mediator. Since the mediator subsequently decays into the DM pair, $t$ can equivalently be written as the invariant mass of the DM system,
\begin{equation}
    t^2 = p_{\phi^*}^2 = (p_{\chi_1} + p_{\chi_2})^2.
\end{equation}
The DM particles escape the detector without leaving a signal, so neither $p_{\chi_{1,2}}$ nor $t$ can be measured directly.
However, for the process $\mu^+\mu^-\to AB$ at a lepton collider with fixed center-of-mass energy $\sqrt{s}$, where $A$ denotes the visible muon pair and $B$ the invisible DM, the invariant mass of $B$ is fully determined by the measured four-momentum of $A$.
Applying this to our process, the invariant mass of the DM pair is reconstructed from that of the muon pair via the recoil mass,
\begin{equation}
    m^2_{\mathrm{rec}} = s + m_{\mu\mu}^2 - 2 \sqrt{s}\, E_{\mu\mu} = (p_{\chi_1}+p_{\chi_2})^2 = t^2,
\end{equation}
where $m_{\mu\mu}$ and $E_{\mu\mu}$ are the invariant mass and energy of the muon pair in the collider frame. This technique, known as the recoil mass method, has been widely used in Higgs measurements and BSM searches at lepton colliders~\cite{Chakrabarty:2014pja, Draper:2018ljh, Han:2020pif, Zhu:2022lzv, Sha:2022bkt, Dasgupta:2023zrh, Chen:2022yiu, Denizli:2023rqe, Forslund:2023reu, Jiang:2024wwa, Li:2024joa, Cheung:2025uaz, Barik:2024kwv}. At the parton level, $\mrec$ coincides exactly with $t$. At the detector level, the finite energy resolution of the final-state muons smears the reconstructed recoil mass.

In \cref{fig::kin_dist}, we show the $\mrec$ distributions for the FDM (left) and VDM (right) models with $g_\psi = 1$, $\sin\alpha = 0.2$, and $m_H = 1, 3, 5~\TeV$ (blue, orange, green) at the detector level. The background is shown as a gray solid line.
A sizable fraction of events have $m^2_{\mathrm{rec}}<0$, which we represent by defining $\mrec\equiv-\sqrt{-m^2_{\mathrm{rec}}}$ for such events. This negative tail arises from finite muon energy resolution.
Concretely, neglecting the muon masses, the dimuon invariant mass is given by $m_{\mu\mu}^2=2E_1E_2(1-\cos\theta_{12})$. The two final-state muons in the VBF process are emitted approximately back-to-back, so that $\theta_{12}\simeq\pi$ and $m_{\mu\mu}^2\simeq4E_1E_2$. We define the energy smearing of the leading muon by $E_{1,\mathrm{det}}=E_{1,\mathrm{gen}}+\delta E_1$ and assume that it gives the dominant contribution to the recoil-mass shift, while neglecting the smearing of the subleading muon. Expanding
$\mrec^2=s+m_{\mu\mu}^2-2\sqrt{s}\,E_{\mu\mu}$ to leading order in $\delta E_1$ then yields
\begin{align}
    m^2_{\mathrm{rec, det}}
    &\approx
    m^2_{\mathrm{rec, gen}}
    +
    \left.
    \frac{\partial \mrec^2}{\partial E_1}
    \right|_{\mathrm{gen}}
    \delta E_1
    \nonumber\\
    &=
    m^2_{\mathrm{rec, gen}}
    +
    \left[
    4E_2 - 2\sqrt{s}
    \right]\delta E_1
    \nonumber\\
    &\approx
    m^2_{\mathrm{rec, gen}}
    -
    2\,\delta E_1\left(\sqrt{s}-2E_2\right),
    \label{eq:mrec_shift}
\end{align}
where $E_2$ is the subleading muon energy and $m^2_{\mathrm{rec, gen}}$ is the generator-level value.
To gauge the size of this shift, a forward muon with $E_1 \simeq 3~\TeV$ and a typical relative resolution of $\delta E_1/E_1 \simeq 10\%$~\cite{Ruhdorfer:2024dgz} gives $\delta E_1 \simeq 300~\GeV$. Combined with $\sqrt{s} - 2E_2 \simeq \sqrt{s} = 10~\TeV$ when $E_2 \ll \sqrt{s}/2$, this amounts to a shift of $|\Delta m_{\mathrm{rec}}^2|$ $\simeq 6~\TeV^2$, or equivalently $|\Delta \mrec|$ $\simeq 2.5~\TeV$. The long tail extending into the negative $\mrec$ region in \cref{fig::kin_dist} can therefore be attributed to this muon energy-smearing effect.

For $m_H = 1~\TeV$, the $\mrec$ distribution exhibits a clear peak around $\mrec \simeq 1~\TeV$ in both scenarios. For $m_H = 3~\TeV$, both distributions peak near $\mrec \simeq m_H$, but the FDM distribution carries a larger fraction of events at lower $\mrec$, whereas the VDM distribution has a sharper peak. For $m_H = 5~\TeV$, the FDM distribution peaks at $\mrec \simeq 1$--$2~\TeV$ and falls off toward $m_H$ without a visible structure there, while the VDM distribution is broad and extends up to $\mrec \simeq 7~\TeV$. In general, the VDM spectra place more events at large $\mrec$ than the FDM ones.

This shape difference follows directly from the different $t$-dependence of the decay widths derived in \cref{eq:gamma_fdm,eq:gamma_vdm}. For FDM, the decay factor scales as $\Gamma_{\phi^*\to \psi\bar{\psi}} (t) \propto g^2_\psi \,t$, whereas for VDM it grows more rapidly, $\Gamma_{\phi^*\to X^\mu X_\mu} (t) \propto g_X^2\, t^3$. As a result, larger virtual masses of the scalar mediator receive relatively more weight in the VDM case than in the FDM case. Since $\mrec = t$, this enhanced contribution from higher-$t$ configurations shifts the VDM $\mrec$ spectrum toward larger values.

\section{Neural Network Selection and Statistical Analysis}
\label{sec:analysis}

\subsection{Training Strategy and Network Architecture}

The VBF signal cross section is at most $\mathcal{O}(1)~\text{fb}$, while the SM background $\mu^+\mu^- \to \mu^+\mu^- \nu\bar\nu$ has a cross section of $987.8~\text{fb}$ after preselection, as shown in Table~\ref{tab:Basiccut}.
We therefore use an NN to distinguish the signal from the background events.
To train the NN, we prepare samples of signal and background events. The signal $\mrec$ distribution depends strongly on $m_H$ and the DM spin, as shown in \cref{fig::kin_dist}. A network trained at a single $m_H$ and DM spin would therefore be tuned to that benchmark. To obtain a single network that can be applied over the whole $(m_H,\sin\alpha)$ plane and for both DM spins, we use a signal sample that is uniform in $\mrec$.

The dataset contains $200$k events for each of the signal and background classes and is split into fractions of $0.7$, $0.15$, and $0.15$ for training, validation, and testing, respectively.
The signal class consists of $100$k FDM and $100$k VDM events. To cover a wide range of $\mrec$, we generate FDM and VDM events at $m_H=1,2,\ldots,10~\TeV$ and combine them into one pool for FDM and one for VDM. We divide each pool into $25~\GeV$ bins of $\mrec$ and draw the same number of events from every bin. Combining the FDM and VDM draws gives a signal dataset that is uniform in $\mrec$ with equal numbers of FDM and VDM events. In the tails, where the statistics are limited, we draw equal numbers of FDM and VDM events, as many as both pools can provide.
The equal FDM and VDM composition in every $\mrec$ bin ensures that the network, which is applied to both hypotheses and whose output is then used to compare them, is not trained to favor either spin.
The signal sample is randomly split into training, validation, and test sets, all of which retain an approximately uniform $\mrec$ distribution. No such flattening is applied to the background. The $200$k background events are drawn from an independent sample generated with {\sc MadGraph5\_aMC@NLO}. The {\sc WHIZARD} sample is used for the results below, not for the training.

Each training event is characterized by the following set of kinematic features, which are used as inputs to the NN.
\begin{align}
\mathcal{K} = \{\,&E_{\mu_1},\, E_{\mu_2},\, \eta_{\mu_1},\, \eta_{\mu_2},\, \phi_{\mu_1},\, \phi_{\mu_2},\, p_T^{\rm miss},\, \phi^{\mathrm{miss}},\, \nonumber\\
& \eta_{\mu_1\mu_2},\, \phi_{\mu_1\mu_2},\, m_{\mu_1\mu_2},\, E_{\mu_1\mu_2},\, \nonumber\\
& \Delta\phi(\mu_1,\mu_2),\, \Delta\eta(\mu_1,\mu_2),\, \Delta R(\mu_1,\mu_2),\, \mrec\},
\label{eq:kinvars}
\end{align}
where $\mu_1$ and $\mu_2$ denote the leading and subleading muons, respectively, ordered by energy. Here, $p_T^{\rm miss}$ is the magnitude of the missing transverse momentum and $\phi^{\mathrm{miss}}$ is its azimuthal angle. Variables with the subscript $\mu_1\mu_2$ describe the dimuon system obtained by adding the four-momenta of the two muons. For example, $\eta_{\mu_1\mu_2}$ is the pseudorapidity of the dimuon system. Quantities with the arguments $(\mu_1,\mu_2)$ describe separations between the two muons. For example, $\Delta R(\mu_1,\mu_2)$ is their angular separation. Before being passed to the NN, each input variable $x$ in $\mathcal{K}$ is normalized as $\hat{x}=(x-\langle x\rangle_{\mathrm{BG}})/\sigma_{x,\mathrm{BG}}$, where $\langle x\rangle_{\mathrm{BG}}$ and $\sigma_{x,\mathrm{BG}}$ are the mean and standard deviation calculated from the background events in the training sample.

\begin{figure}[t!]
\begin{center}
\includegraphics[]{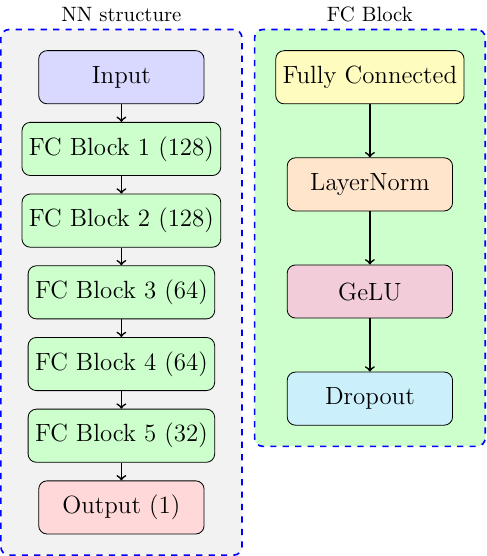}
\end{center}
\caption{Architecture of the NN used in this analysis. The overall network structure is shown on the left. The number in parentheses next to each FC block indicates the number of hidden nodes. The composition of each FC block is shown on the right.}
\label{fig::NN}
\end{figure}

We now describe the structure of the NN. We employ a multilayer perceptron (MLP), which takes as input the kinematic variables defined in \cref{eq:kinvars}. The structure of the network is illustrated in \cref{fig::NN}. The network consists of five fully connected (FC) blocks followed by an output layer. Each FC block sequentially applies a fully connected layer, layer normalization, a Gaussian Error Linear Unit (GeLU)~\cite{1606.08415} activation function, and dropout~\cite{arXiv:1207.0580, Srivastava2014DropoutAS} with a rate of $0.3$. The FC blocks contain $128$, $128$, $64$, $64$, and $32$ hidden nodes, respectively. The output layer is a single fully connected node whose output is passed through a sigmoid function, yielding a score in the range $[0, 1]$. Events from the signal (background) are assigned scores close to $1$ ($0$).

Training is performed using the {\sc Adam} optimizer~\cite{Kingma2014AdamAM} with a mini-batch size of $256$, a learning rate of $10^{-3}$, and a weight decay of $10^{-4}$. Each network is trained for $200$ epochs, and the weights from the epoch with the lowest validation loss are kept, in order to avoid overfitting. The network is trained by minimizing the binary cross-entropy loss
\begin{equation}
L = -\sum_i \left[ y_i \log p_i + (1 - y_i) \log(1 - p_i) \right],
\end{equation}
where $i$ denotes the event index within a mini-batch, $y_i$ is the label of the $i$-th event ($1$ for signal and $0$ for background), and $p_i$ is the output score produced by the network.

Networks trained with identical data and settings but different random seeds yield noticeably different signal efficiencies at a fixed background rejection. We therefore train $16$ networks that differ only in their random seeds and use the average of their output scores as the classifier throughout this work.

To check whether the uniform training sample degrades the performance, we also train two networks dedicated to VDM signals with $m_H=1$ and $5~\TeV$, identical to the main network except for the signal sample. On FDM and VDM test samples with $m_H=1$, $5$, and $9~\TeV$ that are not used in any training, the area under the receiver operating characteristic curve (AUC) of the main network lies within $0.002$ of that of the better dedicated network. At $m_H=1~\TeV$ and the working point adopted below, a dedicated network yields a $1.8$--$2.6$ times larger FDM discovery significance. Such a network, however, is tied to the mediator mass used in its training: the network trained at $m_H=1~\TeV$ yields significances lower than those of the main network by a factor of about two at $m_H=3$ and $5~\TeV$. We therefore adopt the main network, which is not tuned to any particular mediator mass.

\subsection{Spin Discrimination Analysis}

\begin{figure}[t]
\begin{center}
\includegraphics[width=\textwidth]{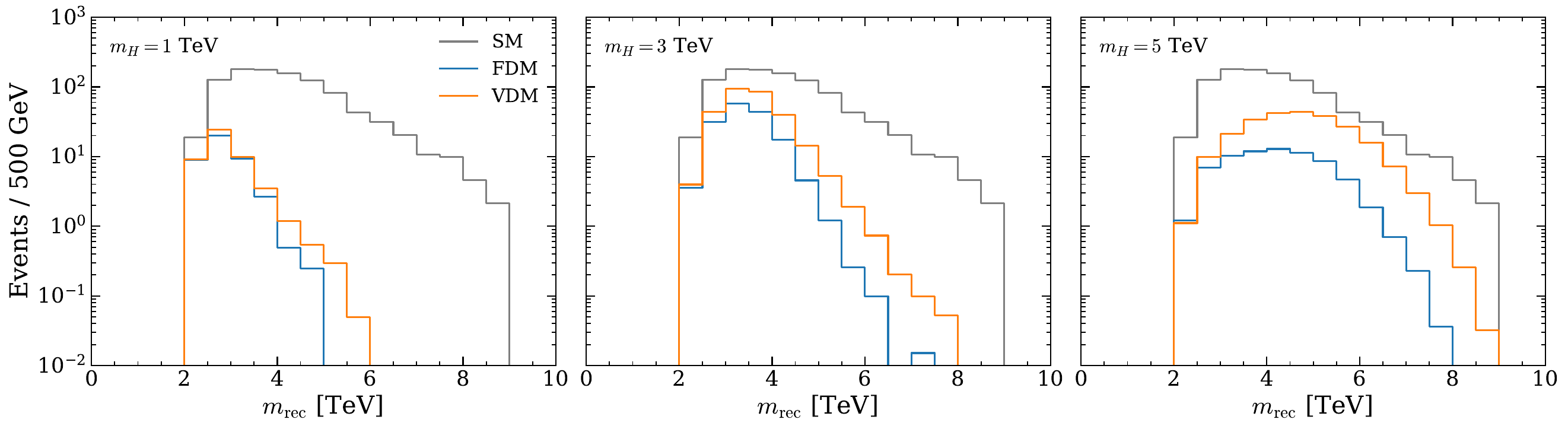}
\end{center}
\caption{Reconstructed $\mrec$ distributions after the NN selection (at a background rejection of $10^4$) for the FDM (blue) and VDM (orange) signals and the SM background (gray), shown for $m_H = 1~\TeV$ (left), $3~\TeV$ (middle), and $5~\TeV$ (right). The benchmark parameters are $m_\psi = m_X = 150~\GeV$, $\sin\alpha = 0.2$, and $g_\psi = 1$, with $g_X$ chosen to match the parton-level FDM cross section. The event yields correspond to an integrated luminosity of $10~\text{ab}^{-1}$.}
\label{fig::mxx-after}
\end{figure}

We first apply the NN selection using the network trained on a signal sample with a uniform $\mrec$ distribution. We choose a working point corresponding to a background rejection factor of $10^4$. This tight working point gives the better spin-discrimination reach in the region where the discrimination is possible, $m_H\gtrsim3~\TeV$. In this region, for $g_\psi=1$, the $2\sigma$ spin-discrimination contour shown in \cref{fig::exclusion_limit} lies at $\sin\alpha\simeq0.11$--$0.15$, compared with $0.12$--$0.20$ for a background rejection of $10^3$, while for $g_\psi=3$ the two agree within $0.01$. A looser selection would instead improve the discovery reach for $m_H\lesssim2~\TeV$, where the signal and background $\mrec$ distributions overlap substantially.

The resulting $\mrec$ distributions for $\sin\alpha=0.2$ and $g_\psi=1$, with $m_H=1$, $3$, and $5~\TeV$, are shown in \cref{fig::mxx-after}. At this working point, the signal efficiencies relative to the preselected events range from approximately $5.3\times10^{-3}$ to $1.3\times10^{-1}$ for FDM and from $6.2\times10^{-3}$ to $4.1\times10^{-1}$ for VDM. The VDM efficiencies are generally higher because the VDM $\mrec$ distribution extends to larger values, while a larger fraction of the FDM distribution overlaps with the background.

As shown in \cref{fig::mxx-after}, the signal distributions differ in shape from the background distribution. To fully exploit this shape information, we construct a test statistic based on a binned log-likelihood ratio~\cite{Dutta:2017sod},
\begin{equation}\label{eq::ts}
q = 2 \ln\!\left[\frac{L\!\left(h^\mathrm{obs}\,\middle|\,h^{\FDM(\VDM)}\right)}{L\!\left(h^\mathrm{obs}\,\middle|\,h^\SM\right)}\right], \qquad
L = \prod_{i=1}^{N_\mathrm{bins}} \mathrm{Poisson}\!\left(h^\mathrm{obs}_i \,\middle|\, h_i\right),
\end{equation}
where $\mathrm{Poisson}(x\,|\,y)$ denotes the Poisson probability of observing $x$ events given an expectation of $y$, and $h^\FDM$, $h^\VDM$, and $h^\SM$ are the histograms of the expected event yields for the FDM, VDM, and SM hypotheses, respectively. The signal histograms $h^\FDM$ and $h^\VDM$ include the SM background contribution. Here, $h^{\mathrm{obs}}$ represents the histogram of event counts generated in each pseudo-experiment under a given hypothesis. The quantities $h_i^{\mathrm{obs}}$ and $h_i$ denote the observed and expected numbers of events in the $i$-th bin, respectively. We use $\mrec$ bins of width $500~\GeV$.
A $5\%$ systematic uncertainty on the bin yields, uncorrelated between bins, is incorporated in the pseudo-experiments, together with the statistical uncertainty of the simulated samples in each bin, added in quadrature.

\begin{figure}[t!]
\begin{center}
\includegraphics[width=\textwidth]{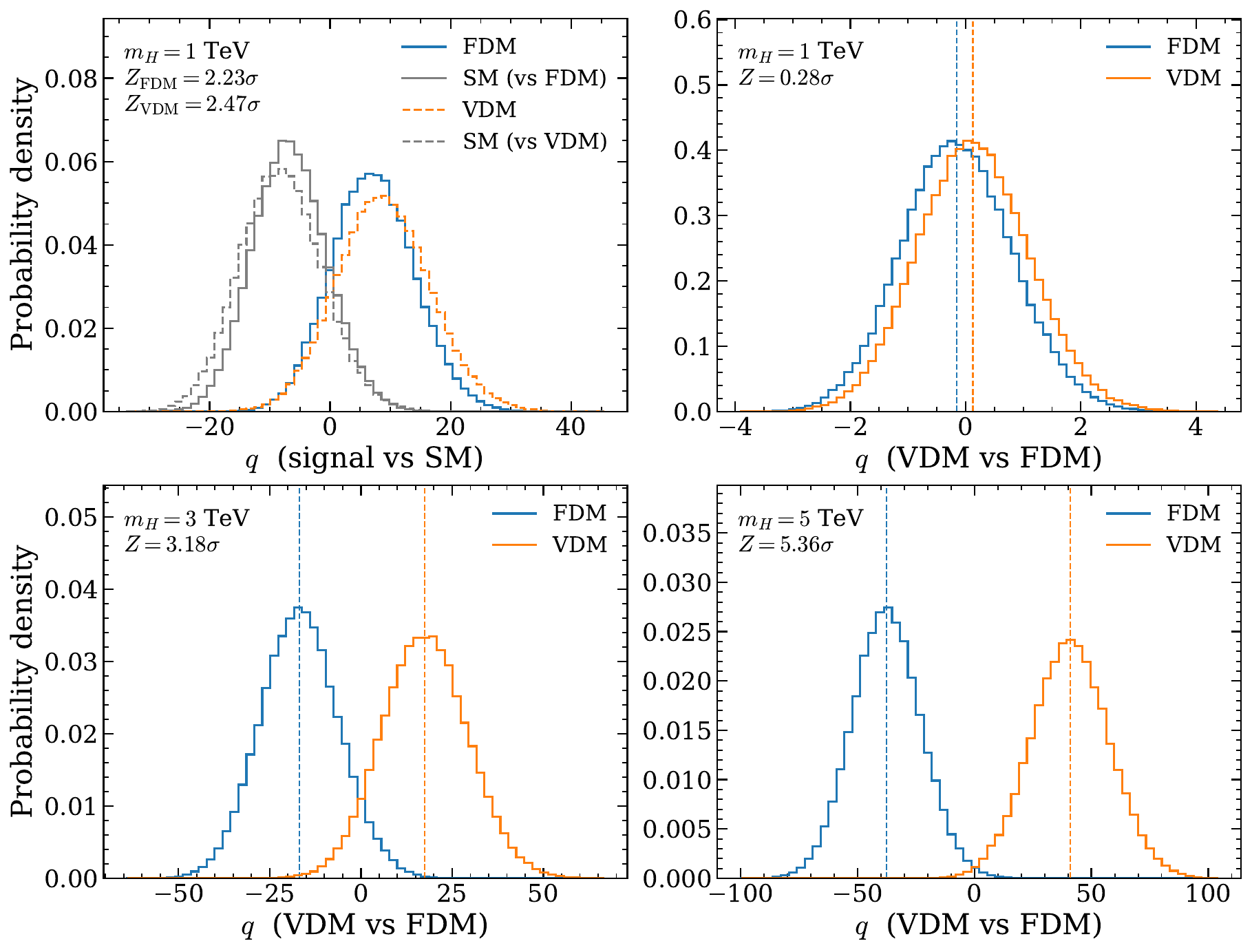}
\end{center}
\caption{Probability densities of the test statistic $q$. The upper left panel shows the $q$ distribution from \cref{eq::ts} for the SM (gray), FDM (blue), and VDM (orange) hypotheses with $m_H = 1~\TeV$, $\sin\alpha = 0.2$, and $g_\psi = 1$. Gray solid (dashed) lines are obtained with the FDM (VDM) hypothesis in the numerator of \cref{eq::ts}.
The remaining panels show the $q$ distribution from \cref{eq::ts_spin} comparing FDM (blue) and VDM (orange) for $m_H = 1~\TeV$ (upper right), $3~\TeV$ (lower left), and $5~\TeV$ (lower right). In these panels, vertical dashed lines indicate the median of each distribution.}
\label{fig::ts_dist}
\end{figure}

The resulting $q$ distributions for the SM background (gray), FDM (blue), and VDM (orange) hypotheses with $m_H=1~\TeV$ are shown in the upper left panel of \cref{fig::ts_dist}. The distributions are approximately Gaussian, with the SM distribution centered at a smaller mean than the signal distributions. From these, we derive the $p$-value, defined as the probability of obtaining a $q$ value larger than the median of the signal $q$ distribution under the SM hypothesis~\cite{Cowan:2010js}. Since the $q$ distribution under the null hypothesis is approximately Gaussian, this $p$-value corresponds to the significance
\begin{equation}
Z = \frac{\tilde{q}_{\mathrm{alt}} - \langle q_{\mathrm{null}} \rangle}{\sigma_{q_{\mathrm{null}}}},
\label{eq:z_from_q}
\end{equation}
where $\tilde{q}_{\mathrm{alt}}$ is the median of the $q$ distribution under the alternative hypothesis (here FDM or VDM), and $\langle q_{\mathrm{null}} \rangle$ and $\sigma_{q_{\mathrm{null}}}$ are the mean and standard deviation under the null hypothesis (here the SM).
We use this Gaussian form because direct counting cannot resolve $p$-values below $1/N_{\rm pseudo}$, where $N_{\rm pseudo}$ is the number of pseudo-experiments. For $N_{\rm pseudo} = 10^5$ at each benchmark point, this limit corresponds to $Z\simeq4.3$. For the parameter scan presented in \cref{sec:result}, we use the same Gaussian approximation with $N_{\rm pseudo} = 2 \times 10^4$ at each parameter point.
The resulting shape-based significances in the FDM scenario are $2.2\,\sigma$, $4.7\,\sigma$, and $1.8\,\sigma$ for $m_H = 1$, $3$, and $5~\TeV$, respectively.

Having established that an excess over the SM background can be observed, the next question is how to discriminate between the FDM and VDM hypotheses. To address this, we perform an analogous likelihood-ratio analysis, taking the VDM scenario as the alternative hypothesis and the FDM scenario as the null hypothesis. The test statistic is defined as~\cite{Dutta:2017sod}
\begin{equation}\label{eq::ts_spin}
    q = 2 \ln\!\left[\frac{L\!\left(h^\mathrm{obs}\,\middle|\,h^\VDM\right)}{L\!\left(h^\mathrm{obs}\,\middle|\,h^\FDM\right)}\right].
\end{equation}
The distribution of $q$ and the corresponding significance are obtained following the same Monte Carlo procedure as described above. The resulting $q$ distributions for $m_H = 1$, $3$, and $5~\TeV$ are shown in the upper right and lower panels of \cref{fig::ts_dist}, yielding discrimination significances of $Z = 0.28\,\sigma$, $3.18\,\sigma$, and $5.36\,\sigma$, respectively. As expected from \cref{fig::mxx-after}, the FDM and VDM $\mrec$ distributions are nearly indistinguishable for $m_H = 1~\TeV$, making discrimination challenging. For heavier mediator masses, the shape differences become more pronounced, leading to increased discrimination significance.

In this study, we adopt FDM as the null hypothesis, following the convention of Ref.~\cite{Dutta:2017sod}.
As shown in \cref{fig::ts_dist}, the $q$ distribution under the VDM hypothesis is broader than that under the FDM hypothesis. Since the standard deviation of the null distribution enters the denominator of \cref{eq:z_from_q}, the discrimination significance depends on the choice of the null hypothesis. Taking VDM as the null hypothesis reduces the discrimination significance by about $10\%$ at $m_H=3$ and $5~\TeV$. For example, at $m_H=5~\TeV$, the significance decreases from $5.4\,\sigma$ to $4.7\,\sigma$.

\section{Results}
\label{sec:result}

\begin{figure}[htbp]
\begin{center}
\includegraphics[width=\textwidth]{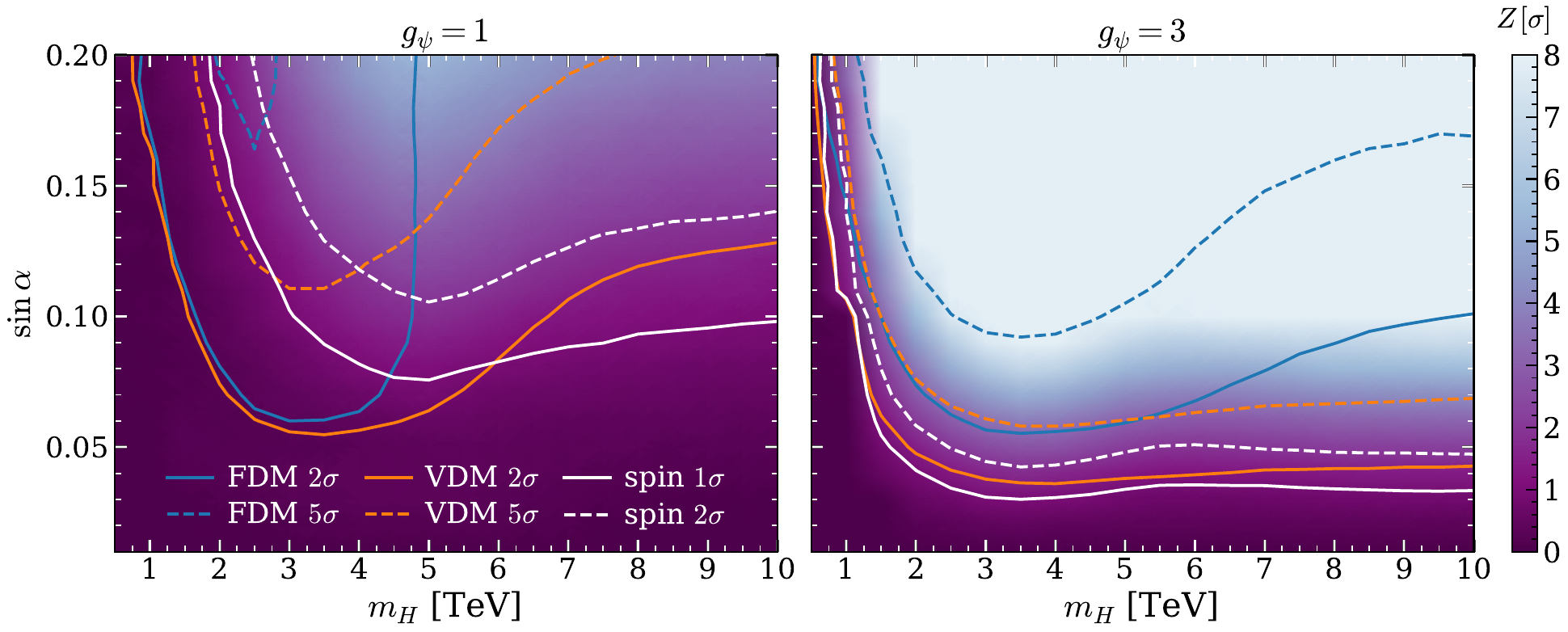}
\end{center}
\caption{Observation and spin-discrimination reach in the $(m_H, \sin\alpha)$ plane at a $10~\TeV$ muon collider with an integrated luminosity of $10~\text{ab}^{-1}$, for $g_\psi = 1$ (left) and $g_\psi = 3$ (right). Solid and dashed colored lines indicate the $2\sigma$ and $5\sigma$ observation contours for FDM (blue) and VDM (orange). White solid and dashed lines indicate the $1\sigma$ and $2\sigma$ FDM--VDM discrimination contours. The color map shows the spin-discrimination significance $Z$. In both panels, $g_X$ is chosen such that the parton-level VDM cross section matches the FDM value at each point.}
\label{fig::exclusion_limit}
\end{figure}

In this section, we map out the parameter space to identify the regions where the FDM and VDM signals can be discovered and where spin discrimination between the two models is possible. We require a significance of $5\sigma$ for discovery and use $2\sigma$ as the criterion for spin discrimination.
The results are shown in \cref{fig::exclusion_limit}, with the left panel corresponding to $g_\psi=1$ and the right panel to $g_\psi=3$. As noted earlier, $g_X$ is determined at each parameter point such that the parton-level VDM cross section matches the corresponding FDM cross section. Consequently, $g_X$ varies across the parameter plane.

For $g_\psi=1$, FDM reaches the $5\sigma$ level only in a narrow window around $m_H\simeq2$--$2.5~\TeV$, for $\sin\alpha\gtrsim0.16$. The discovery reach deteriorates rapidly for $m_H\gtrsim3~\TeV$. For VDM, the value of $\sin\alpha$ required for a $5\sigma$ discovery is smallest, $\sin\alpha\simeq0.11$, for $3~\TeV\lesssim m_H\lesssim3.5~\TeV$, and increases for heavier mediators, exceeding the scanned range $\sin\alpha\le0.2$ for $m_H\gtrsim8~\TeV$. Neither FDM nor VDM reaches $5\sigma$ for $m_H\lesssim1.5~\TeV$ within the scanned range. Spin discrimination is difficult for $m_H\lesssim2.5~\TeV$ because the FDM and VDM $\mrec$ distributions are similar. For $m_H\gtrsim3~\TeV$, the two models can be discriminated for $\sin\alpha\gtrsim0.11$--$0.15$, with the best reach around $m_H\simeq5~\TeV$.

The larger signal rate for $g_\psi=3$ improves both the discovery and spin-discrimination reaches. FDM can be discovered for larger values of $m_H$ than in the $g_\psi=1$ case. The VDM discovery reach extends down to $\sin\alpha\simeq0.06$, while spin discrimination becomes possible for $\sin\alpha\gtrsim0.05$ in the heavy-mediator region.

Distinguishing between the FDM and VDM hypotheses can provide useful guidance for dark sector model building. Our analysis assumes a relatively light DM mass, $m_\chi=m_\psi=m_X=150~\GeV$, and finds that spin discrimination is possible for a heavy scalar mediator and a small Higgs mixing angle.
DM self-interactions mediated by the SM-like Higgs boson $h$ and the dark Higgs boson $H$ are also suppressed in this region by the small mixing angle $\sin\alpha$ and the large mediator mass $m_H$, respectively, unless the dark sector coupling is sufficiently large.

Although the $\mrec$ distribution alone cannot uniquely identify the underlying dark sector model, the two non-minimal models discussed in \cref{sec:nonminimal} illustrate possible interpretations of such a measurement.
If the $\mrec$ distribution favors VDM, one possible realization is the fermion--vector two-component DM model, in which the dark gauge boson $X_\mu$ is pair-produced through the Higgs portal, even when the dark fermion $\psi$ accounts for most of the observed DM abundance. In this model, the mass of $X_\mu$ originates from the spontaneous breaking of a dark gauge symmetry.
Similarly, if the $\mrec$ distribution favors FDM, one possible realization is the two-fermion scenario, in which an off-diagonal dark Yukawa interaction allows the stable DM particle to be produced in association with a long-lived fermionic DM impostor.

Lastly, our spin-discrimination analysis sets the FDM and VDM cross sections equal at the parton level, so the discrimination comes entirely from their different $\mrec$ shapes. This shape difference also leads to different numbers of events after the NN selection, which is more efficient at large $\mrec$. If the signal normalization were instead treated as unknown, the reach would be weaker. The analysis also assumes that the DM mass is known. The FDM $\mrec$ distribution depends on $m_\psi$, because its parton-level spectrum is weighted toward invariant masses close to the threshold $2m_\psi$. If the DM mass were to be determined from the same data, a potential degeneracy between the DM mass and spin in the $\mrec$ distribution could weaken the spin-discrimination reach.

\section{Conclusion}
\label{sec:conclusion}

The simplest single-component WIMP models are strongly constrained by the observed DM relic density and direct-detection experiments.
We argued that these constraints can be relaxed in non-minimal dark sectors, as illustrated by a fermion--vector two-component DM model and a two-fermion model with a DM impostor at colliders.
We also showed that their collider signatures can be described by minimal Higgs portal models. Based on this connection, we studied the discrimination between FDM and VDM at a $\sqrt{s}=10~\TeV$ muon collider.

The signal is produced through VBF in the process $\mu^+\mu^-\to\mu^+\mu^-+h^*/H^*(\to\chi\chi)$. The invariant mass of the invisible system can be reconstructed from the final-state muons using the recoil mass $\mrec$. The different DM spins lead to different recoil-mass distributions, with the VDM contribution extending to higher $\mrec$ than the FDM contribution.
We used an NN to suppress the inclusive SM background and then performed an analysis of the $\mrec$ distribution using a binned log-likelihood ratio, assuming equal parton-level cross sections for FDM and VDM.

We find that spin discrimination is difficult for a light mediator because the recoil-mass distributions are similar. For $3~\TeV\lesssim m_H\lesssim10~\TeV$, a $10~\TeV$ muon collider with an integrated luminosity of $10~\mathrm{ab}^{-1}$ can discriminate between FDM and VDM at the $2\sigma$ level for $\sin\alpha\gtrsim0.11$--$0.15$ when $g_\psi=1$ and for $\sin\alpha\gtrsim0.05$ when $g_\psi=3$. In this region, scalar-mediated DM self-interactions are also expected to be small because $h$ exchange is suppressed by the small $\sin\alpha$ and $H$ exchange by the large $m_H$, unless the dark-sector coupling is sufficiently large.

Distinguishing between FDM and VDM can guide dark sector model building.
For a common benchmark DM mass of $m_\chi=150~\GeV$, the VDM and FDM scenarios predict a larger fraction of events at high and low $\mrec$, respectively. The two non-minimal models discussed in \cref{sec:nonminimal} illustrate possible interpretations of these signatures.
A VDM-like distribution could arise in the fermion--vector two-component DM model, in which the dark gauge boson $X_\mu$ is pair-produced through the Higgs portal, even when the dark fermion $\psi$ accounts for most of the observed DM abundance. In this model, the mass of $X_\mu$ originates from the spontaneous breaking of a dark gauge symmetry. Similarly, an FDM-like distribution could arise in the two-fermion scenario, in which an off-diagonal dark Yukawa interaction allows the stable DM particle to be produced in association with a long-lived fermionic DM impostor.

\acknowledgments

This work has been supported by the Center for Advanced Computation at Korea Institute for Advanced Study. Jinheung Kim has been supported by a KIAS Individual Grant (PG099202) at Korea Institute for Advanced Study. XD, JL have been supported by the National Natural Science Foundation of China under grant No. 12675138 and the Natural Science Foundation of Sichuan Province under grant No. 2026NSFSC0034. PK is supported in part by the KIAS QUC Grant QP021402 and by the Ministry of Science and ICT through the National Research Foundation of Korea (RS-2025-24803289).
Jeong Han Kim thanks APCTP, Pohang, Korea, for its hospitality during the TRP program APCTP-2026-T02, from which this work benefited.
Jeong Han Kim is supported in part by the National Research Foundation of Korea (NRF) Grant No. RS-2026-25484206, the BK-21 FOUR program through NRF, and the Institute of Information \& Communications Technology Planning \& Evaluation (IITP)-Information Technology Research Center (ITRC) Grant No. IITP-2025-RS-2024-00437284.

\bibliographystyle{jhep}
\bibliography{main}
\end{document}